\documentclass[conference]{IEEEtran}
\IEEEoverridecommandlockouts
\usepackage{cite}
\usepackage{amsmath,amssymb,amsfonts}
\usepackage{algorithmic}
\usepackage{graphicx}
\usepackage{hyperref}
\usepackage{textcomp}
\usepackage{xcolor}
\def\BibTeX{{\rm B\kern-.05em{\sc i\kern-.025em b}\kern-.08em
    T\kern-.1667em\lower.7ex\hbox{E}\kern-.125emX}}
\begin{document}

\title{Quantum Debugging in Action: \\
Statistical and State Vector Assertions\\
\thanks{This work was supported in part by the U.S. Department of Energy, Office of Science, National Quantum Information Science Research Centers, Co-design Center for Quantum Advantage (C2QA) under contract number DE-SC0012704.}
}

\author{
\IEEEauthorblockN{Coco Gong, Rena Feng, Era Thaqi, Margaret Martonosi}
\IEEEauthorblockN{\textit{Princeton University}}
\IEEEauthorblockA{
Email Correspondence: cocogong@princeton.edu}
}
\maketitle

\begin{abstract}
Debugging quantum programs presents fundamentally different challenges from classical debugging: quantum systems have exponentially large state spaces, and measuring a quantum state collapses it. Our assertion-based approach provides debugging support despite these constraints, and we implement it in NVIDIA CUDA-Q, which has recently gained rapid adoption due to its GPU-accelerated simulation and hardware integration capabilities. This tool, QDB3, provides a Python assertions library that extends prior work in sampling-based assertions with state vector assertions that directly inspect simulated amplitudes. We demonstrate the complementary usage of both assertion forms in a set of teaching examples, including deterministic, variational, and other circuit types.
\end{abstract}


\section{Introduction}
Debugging quantum programs is fundamentally difficult: their state spaces grow exponentially, and measuring quantum states irreversibly collapses them. We address these challenges in the NVIDIA CUDA-Q platform with an assertion-based debugging framework, implementing two complementary assertion types. \textit{State vector assertions} inspect amplitudes available only in simulation; they scale exponentially with qubit count, but directly provide a mathematically exact assertion over the quantum state. \textit{Statistical assertions} sample multiple shots over a circuit and analyze the resulting distribution; they are fundamentally probabilistic, but scale flexibly and generalize to hardware deployment. This paper demonstrates the complementary nature of both assertion types in an assorted set of circuits.

\section{Approach}

A framework for quantum debugging through statistical assertions was first presented by Huang and Martonosi \cite{huang2019} (QDB1). This approach used repeated shots to collect a sampling distribution of measurement outcomes, then matched it against one of three possible quantum states based on a chi-square hypothesis test. More recently, Li et al. \cite{li2025} improved the tool with more robust statistical testing and further adapted the assertions to CUDA-Q (QDB2).

This paper presents QDB3. First, we implement state vector assertions, which are simulator-only assertions that directly inspect simulated amplitudes to identify quantum states. They offer two main advantages: \textit{mathematical exactness}, where assertions operate using mathematical definitions of each target quantum state instead of statistical tests over non-deterministic sampling distributions, and \textit{execution continuity}, where assertions verify states at different points of a single simulation pass, instead of requiring fresh shots from scratch per checkpoint. Second, we assemble a set of teaching examples demonstrating the complementary usage of these two assertion types across debugging workflows in a variety of circuits. Two examples are shown in Section \ref{sec:usage}.

\section{Implementation}

We implement the state vector assertions as follows. Let $\vec{p} \in \mathbb{R}^{2^n}$ be the vector of measurement outcome probabilities over all $2^n$ basis states. Here, each $p_i$ is derived as the squared magnitude of the corresponding state vector amplitude.

{\bf Classical State Assertion:}
A register is considered to be in a classical state if its probability mass is concentrated on a single, deterministic bitstring. We identify the index $i^* = \arg \max_i p_i$ that has the highest probability and check $p_{i^*} \approx 1$ within the range of some tolerance $\epsilon$. The index $i^*$ can also be user-specified.

{\bf Uniform State Assertion:}
A register is considered to be in a uniform state if all $2^n$ possible basis states are equally likely. We compute the maximum deviation from the expected uniform probability $\max_i | p_i - \frac{1}{2^n}|$ and check that this value is less than some tolerance $\epsilon$.

{\bf Product State Assertion:}
For a quantum system with subsystems $A$ and $B$, a state is a product state if and only if the joint density matrix factors as $\rho_{AB} = \rho_A \otimes \rho_B$. We compute the \textit{reduced density matrix} $\rho_A$ of subsystem $A$ by tracing out subsystem $B$ from the full state: $\rho_A = \text{Tr}_B(\rho_{AB})$. Then, we check whether $\rho_A$ is a pure state by computing its \textit{purity} $\text{Tr}(\rho^2_A) \approx 1$ with some tolerance $\epsilon$. Any entanglement will cause the purity to fall below 1.

\section{Usage Examples}
\label{sec:usage}

\begin{figure}[!t]
    \centering
    \textbf{\small Bernstein-Vazirani (with Bug)}
    \includegraphics[width=\columnwidth]{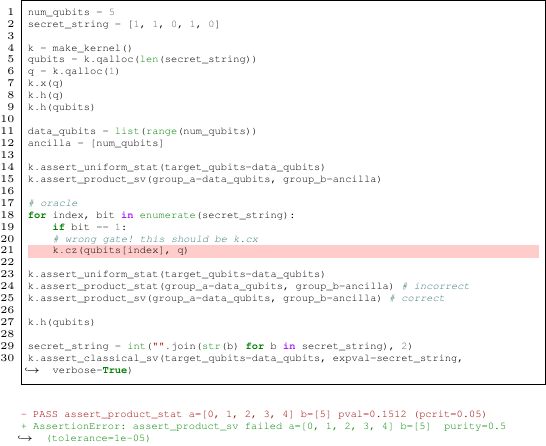}
    \caption{Bernstein-Vazirani usage example. For the bug in \textbf{line 21}, the statistical product assertion on line 24 incorrectly passes, but the state vector version on line 25 catches the entanglement.}
    \label{fig:bv}
\end{figure}

Figure \ref{fig:bv} shows a dynamic kernel implementation of the Bernstein-Vazirani algorithm. We place assertions in three major locations according to QDB2 \cite{li2025}:

{\bf Lines 14-15:}
Before the oracle, the data qubits should be in a uniform superposition amongst themselves, as well as a product state with the ancilla qubit.

{\bf Lines 23-25:}
After the oracle, the phase kickback mechanism should have maintained the same uniform and product properties as before the oracle. However, \textbf{line 21} contains a bug that applies a CZ gate instead of a CX gate, which creates unintended entanglement between the input register and the ancilla qubit. The statistical assertion on line 24 misses this, but the state vector assertion on line 25 catches it.

{\bf Line 30:}
The final measurement should deterministically result in the secret string. QDB3 allows explicitly passing the secret string as the expected value in this classical state assertion.

\begin{figure}[!t]
    \centering
    \textbf{\small Quantum Approximate Optimization Algorithm}
    \includegraphics[width=\columnwidth]{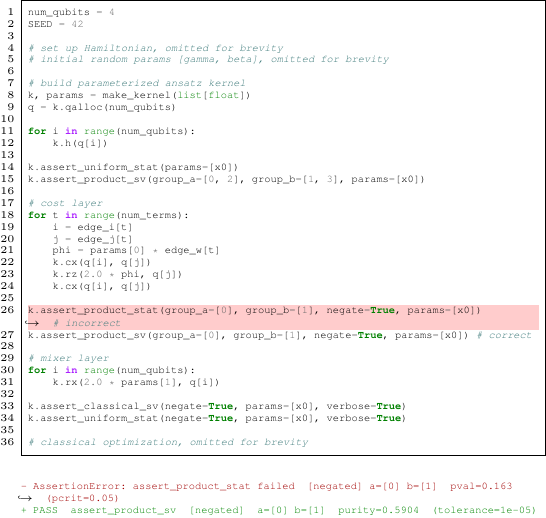}
    \caption{Quantum Approximate Optimization Algorithm usage example. For the product assertion on \textbf{line 26}, the statistical assertion incorrectly fails, but the state vector version detects entanglement at the amplitude level.}    
    \label{fig:qaoa}
\end{figure}

Figure \ref{fig:qaoa} shows a dynamic kernel implementation of a Quantum Approximate Optimization Algorithm. We place assertions at the following checkpoints:

{\bf Lines 14-15:}
Before entanglement, the qubits should be in a separable uniform superposition. Our choice of assertion type matches the nature of the property being checked: uniformity is a distributional property that we check via sampling, while separability is a structural property that benefits from state vector inspection.

{\bf Lines 26-27:}
After the cost layer, the ZZ rotation should have entangled the qubits by applying relative phases. These operations are diagonal in the computational basis, which causes the entanglement to be invisible in this basis. A product assertion via sampling fails here (line 26), but succeeds with state vector inspection (line 27).

{\bf Lines 33-34:}
After the full ansatz, the state should be biased away from the uniform but not collapsed to one bit string. We apply negated assertions to verify these properties.

\section{Conclusion}
The teaching examples in this paper demonstrate the complementary nature of state vector and statistical assertions, specifically with respect to properties invisible to sampling regardless of shot count but visible in amplitude inspection. These circuits are constructed with CUDA-Q's dynamic kernel pattern\cite{cudaq-kerneltypes}. While QDB3's decoupled design allows both static and dynamic kernels to call assertions, neither pattern cleanly supports mid-circuit assertions due to their compilation methods, motivating co-design between assertion frameworks and CUDA-Q's kernel compilation model. Overall, this presents a development workflow that begins with state vector assertions in early-stage debugging on small circuits in simulator environments, then transitions thoughtfully to statistical assertions as circuits scale towards hardware deployment.

\bibliography{references}

\begin{thebibliography}{1}
\providecommand{\url}[1]{#1}
\csname url@samestyle\endcsname
\providecommand{\newblock}{\relax}
\providecommand{\bibinfo}[2]{#2}
\providecommand{\BIBentrySTDinterwordspacing}{\spaceskip=0pt\relax}
\providecommand{\BIBentryALTinterwordstretchfactor}{4}
\providecommand{\BIBentryALTinterwordspacing}{\spaceskip=\fontdimen2\font plus
\BIBentryALTinterwordstretchfactor\fontdimen3\font minus \fontdimen4\font\relax}
\providecommand{\BIBforeignlanguage}[2]{{%
\expandafter\ifx\csname l@#1\endcsname\relax
\typeout{** WARNING: IEEEtran.bst: No hyphenation pattern has been}%
\typeout{** loaded for the language `#1'. Using the pattern for}%
\typeout{** the default language instead.}%
\else
\language=\csname l@#1\endcsname
\fi
#2}}
\providecommand{\BIBdecl}{\relax}
\BIBdecl

\bibitem{huang2019}
\BIBentryALTinterwordspacing
Y.~Huang and M.~Martonosi, ``Statistical assertions for validating patterns and finding bugs in quantum programs,'' in \emph{Proceedings of the 46th International Symposium on Computer Architecture}, ser. ISCA ’19.\hskip 1em plus 0.5em minus 0.4em\relax ACM, 2019, p. 541–553. [Online]. Available: \url{http://dx.doi.org/10.1145/3307650.3322213}
\BIBentrySTDinterwordspacing

\bibitem{li2025}
J.~Li, E.~Rubinshtein, and M.~Martonosi, ``Statistical assertions for debugging quantum circuits and states in {CUDA-Q},'' in \emph{2025 IEEE International Conference on Quantum Computing and Engineering (QCE)}.\hskip 1em plus 0.5em minus 0.4em\relax IEEE, 2025, pp. 2074--2081.

\bibitem{cudaq-kerneltypes}
\BIBentryALTinterwordspacing
{NVIDIA Corporation}, ``{CUDA-Q} {Python} {API},'' accessed: April 25, 2026. [Online]. Available: \url{https://nvidia.github.io/cuda-quantum/latest/api/languages/python_api.html}
\BIBentrySTDinterwordspacing

\end{thebibliography}
\bibliographystyle{IEEEtran}

\end{document}